\documentclass[11pt,letterpaper]{article}
\usepackage[utf8]{inputenc}
\usepackage[T1]{fontenc}
\usepackage[margin=1in]{geometry}
\usepackage{lmodern,microtype}
\usepackage{amsmath,amssymb,amsthm,mathtools}
\allowdisplaybreaks[2]
\numberwithin{equation}{section}
\usepackage{enumitem,graphicx}
\setlist{leftmargin=1.9em,itemsep=3pt,topsep=4pt,parsep=0pt}
\usepackage[font=small,labelfont=bf,labelsep=period]{caption}
\usepackage[dvipsnames]{xcolor}
\usepackage{tikz}
\usetikzlibrary{calc}
\definecolor{DarkRed}{rgb}{0.50,0.10,0.10}
\definecolor{DarkBlue}{rgb}{0.10,0.21,0.45}
\definecolor{ForestGreen}{rgb}{0.07,0.37,0.24}
\definecolor{sea}{HTML}{087476}
\definecolor{clay}{HTML}{AA421D}
\usepackage{xurl}
\usepackage[colorlinks=true,linkcolor=DarkRed,citecolor=ForestGreen,
  urlcolor=DarkBlue,linktocpage=true,pagebackref=true,
  bookmarksopen=true,bookmarksnumbered=true,
  pdfauthor={Kun He and Wenjie Jian},
  pdftitle={Effective Noncancellation and Positivity for Simple Linear Recurrences}]{hyperref}
\usepackage{bookmark}
\renewcommand*{\backref}[1]{}
\renewcommand*{\backrefalt}[4]{\ifcase #1\relax\or
  \textcolor{gray}{\small(Cited on p.~#2.)}\else
  \textcolor{gray}{\small(Cited on pp.~#2.)}\fi}
\usepackage[capitalize,nameinlink,noabbrev]{cleveref}
\usepackage{thmtools,thm-restate}
\declaretheorem[name=Theorem,numberwithin=section]{theorem}
\declaretheorem[name=Proposition,sibling=theorem]{proposition}
\declaretheorem[name=Lemma,sibling=theorem]{lemma}

\declaretheorem[name=Arithmetic Input,sibling=theorem,style=definition]{arithinput}
\crefname{arithinput}{Arithmetic Input}{Arithmetic Inputs}
\Crefname{arithinput}{Arithmetic Input}{Arithmetic Inputs}
\newcommand{\N}{\mathbb{N}}
\newcommand{\Q}{\mathbb{Q}}
\newcommand{\Z}{\mathbb{Z}}
\newcommand{\R}{\mathbb{R}}
\newcommand{\C}{\mathbb{C}}
\newcommand{\T}{\mathbb{T}}

\newcommand{\Th}{\mathcal{T}}
\newcommand{\sQ}{{}^{*}\Q}
\newcommand{\sR}{{}^{*}\R}
\newcommand{\sC}{{}^{*}\C}
\newcommand{\sN}{{}^{*}\N}
\newcommand{\sK}{{}^{*}K}
\newcommand{\dlog}{\mathrm{d}\log}
\DeclareMathOperator{\Gal}{Gal}
\DeclareMathOperator{\disc}{disc}
\DeclareMathOperator{\RePart}{Re}
\title{\textbf{Effective Noncancellation and Positivity\\for Simple Linear Recurrences}}
\author{Kun He\thanks{Renmin University of China. Email: \texttt{hekun2023@ruc.edu.cn}.}
  \and Wenjie Jian\thanks{Beijing Institute of Technology. Email: \texttt{1120233310@bit.edu.cn}.}}
\date{}

\begin{document}
\maketitle
\begin{abstract}
The Positivity Problem asks whether every term of an integer linear
recurrence sequence is nonnegative. For recurrences with distinct
characteristic roots, the classical test for eventual nonnegativity leaves
open how much of the sequence to inspect. We give an alternative proof
of decidability in arbitrary order for this class, using at most one
lower-bound query for the squared modulus of a power sum with bases on
the unit circle. Our arithmetic input is the logarithmic Jacobian inequality
for algebraic charts in OpenAI's preprint on Vojta's conjecture. Over a
field of small-height rationals in a nonstandard model, we construct one
derivation that acts diagonally on the summands and controls logarithmic
derivatives at a prescribed complex embedding. Vandermonde inversion
then bounds every summand in terms of the sum, even when the sum has
many new prime factors. A finite first-order refutation yields a computable
cutoff, with no running-time estimate.
\end{abstract}

\begingroup\small
\noindent\textbf{AI disclosure and status of this draft.}
GPT-6.3 Astra produced the core proof of the main theorem.
Over the next few weeks, we will revise the entire manuscript for clarity,
precision, and consistency.
\par\endgroup

\section{Introduction}\label{sec:intro}

Suppose a program reports that an integer sequence has only finitely many
negative terms. How far should we run the recurrence to find out whether
there are any? For linear recurrences with distinct characteristic roots,
this question separates two decision problems on the same input. Write $\N=\{0,1,\ldots\}$.
\emph{Positivity} asks whether $u_n\ge 0$ for every $n\in\N$.
\emph{Ultimate Positivity} asks whether there exists an $N$ such that
$u_n\ge 0$ for every $n\ge N$.

Ouaknine and Worrell decided Ultimate Positivity for simple recurrences of
every order~\cite[Theorem~4.3]{OWultimate}. Their test determines the sign
of a continuous function on the closure of a rotation orbit. A theorem on
sums of $S$-units ensures that the test gives the correct eventual answer.
As they point out, the argument leaves $N$ unspecified. An effective
bound on $N$ would turn the same test into a decision procedure for
Positivity. We give such a procedure, using a different proof of the
growth estimate needed by the test.

\subsection{Results and scope}

An integer linear recurrence sequence (LRS) is specified by an order $d\ge1$,
coefficients $a_0,\ldots,a_{d-1}\in\Z$ with $a_0\ne0$, and initial values
$u_0,\ldots,u_{d-1}\in\Z$. It satisfies
\begin{equation}\label{eq:lrs}
  u_{n+d}=\sum_{j=0}^{d-1}a_j u_{n+j}\qquad(n\in\N).
\end{equation}
We call the input \emph{simple} if $X^d-\sum_{j<d}a_jX^j$ has distinct
complex roots. The presentation need not have minimum order.

\begin{restatable}[Positivity]{theorem}{positivitythm}\label{thm:main}
There is a single algorithm that, given a simple integer LRS of arbitrary
order, decides whether $u_n\ge0$ for all $n\in\N$. On a negative answer it
returns an index $n$ with $u_n<0$.
\end{restatable}

The order is part of the input. Zeros are allowed, including entire
arithmetic progressions of zeros. The algorithm will either find a
negative term or produce a bound beyond which nonnegativity is guaranteed
and check the remaining finite prefix.

Here is the arithmetic problem that determines how long that prefix must be.
We give a complex algebraic number by specifying its real and imaginary
parts, each by a nonzero rational polynomial and a rational open interval
isolating one distinct real root. A power sum is \emph{nondegenerate} if
the quotient of any two bases with different indices is not a root of unity.

\begin{restatable}[Effective noncancellation]{theorem}{powerthm}\label{thm:power}
Given $s\ge1$, nonzero complex algebraic numbers $c_i,z_i$ with $|z_i|=1$,
and a rational $0<b<1$, suppose $S(m)=\sum_{i=1}^s c_i z_i^m$ is
nondegenerate. One can compute $M\in\N$ such that
\begin{equation}\label{eq:power}
                 |S(m)|>b^m \qquad\text{for every integer }m\ge M.
\end{equation}
\end{restatable}

The embedding specified by the input matters. A different conjugate of a
base can even have modulus greater than one. The strict inequality in
\eqref{eq:power} also excludes exact zeros, with no preliminary search for
vanishing subsums.
We show in \cref{prop:batch} that any nonempty finite batch of these
computations reduces to a single instance with $b=1/2$, in which $S$ is
a squared modulus and the coefficient of the base~$1$ is~$1$.
In particular the entire decision procedure needs at most one call to
the cutoff algorithm, regardless of the number of residue classes.

\paragraph{Arithmetic input and concurrent work.}
Both theorems use an intermediate result of \mbox{OpenAI}~\cite[Sections~2 and~8]{OAI},
stated precisely as \cref{in:charts}. It concerns logarithmic Jacobians
in models of a fixed recursive theory. We take this result, including the
existence of a model of the theory, from the cited preprint.
We give an alternative proof of a decision result also obtained in two
contemporaneous manuscripts~\cite{Astra,Anon}.
In particular, the work of GPT-6.3 Astra, piloted by
Francesco Baccetti~\cite[Corollary~3.3 and Theorem~6.1]{Astra},
gives a more general local growth estimate and a uniform bound for
Positivity. Our contribution is a proof of \eqref{eq:power} that starts
from an inequality over rational places and recovers all summands by a
single Vandermonde inversion. We also give the reduction to one
normalized square. Neither manuscript is used as a premise.

\subsection{A zero curve in an order-ten example}\label{sec:example}

Consider the example of Bacik et al.~\cite[Section~8.4, Eq.~(16)]{Survey}.
Put $\alpha=-4+7i$, $\beta=8+i$ and
\[
   w_n=\alpha^n+\bar\alpha^n+2\beta^n+2\bar\beta^n,\qquad
   u_n=w_n^2-2^n .
\]
Both bases have modulus $\sqrt{65}$. Squaring produces eight distinct
nonreal bases (the four products $\alpha^2,\beta^2,\alpha\beta,
\alpha\bar\beta$ and their conjugates) and the real base $65$.
All have nonzero coefficients. The base $2$ brings the order to ten.
The roots are Gaussian integers closed under conjugation, so their monic
product polynomial has integer coefficients, and the initial values are
integers.

\begin{figure}[tbp]
\centering
\begin{tikzpicture}[x=.028cm,y=.0105cm,font=\small]
  \fill[DarkBlue!2] (0,0) rectangle (360,360);
  \foreach \x in {90,180,270} {
    \draw[black!12] (\x,0)--(\x,360);
    \draw[black!12] (0,\x)--(360,\x);
  }
  \draw[black!50,thin] (0,0) rectangle (360,360);
  \draw[clay,line width=1.15pt] plot[domain=0:360,samples=121]
     (\x,{acos(-cos(\x)/2)});
  \draw[clay,line width=1.15pt] plot[domain=0:360,samples=121]
     (\x,{360-acos(-cos(\x)/2)});
  \foreach \n in {0,...,99} {
     \fill[sea] ({mod(119.7448813*\n,360)},{mod(7.12501635*\n,360)}) circle[radius=1.25pt];
  }
  \foreach \x/\s in {0/0,90/{\pi/2},180/\pi,270/{3\pi/2},360/{2\pi}} {
    \node[below] at (\x,0) {$\s$};
    \node[left] at (0,\x) {$\s$};
  }
  \node[above] at (0,365) {$Y$};
  \node[right] at (362,0) {$X$};
\end{tikzpicture}
\caption{For $x=\arg(-4+7i)$ and $y=\arg(8+i)$, the dots show
$(nx,ny)$ modulo $2\pi$ for $0\le n<100$. Opposite edges are identified.
The curves are the zeros of $f(X,Y)=2\cos X+4\cos Y$. A term $u_n$ is
negative exactly when $|f(nx,ny)|<(2/65)^{n/2}$. Density alone gives
no comparison at this scale.}
\label{fig:torus}
\end{figure}
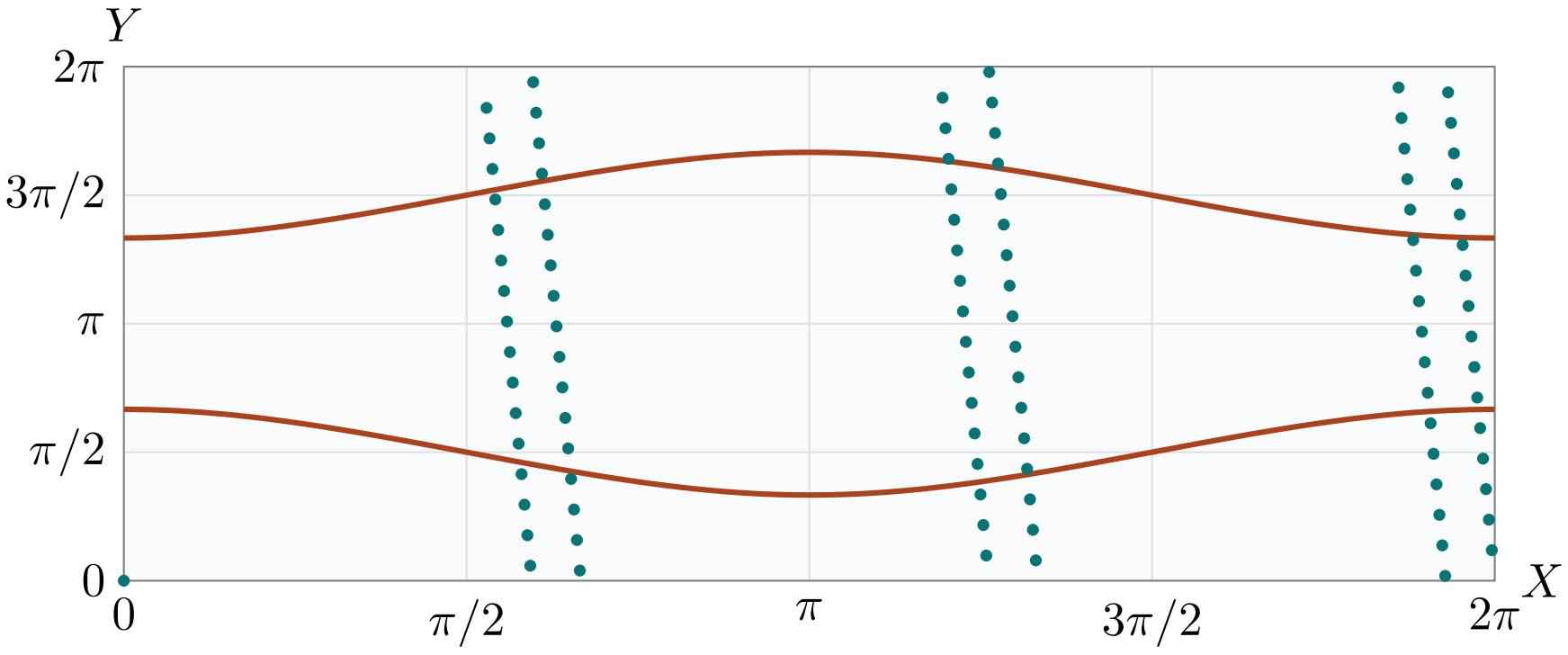

With $x=\arg\alpha$ and $y=\arg\beta$ we have
\[
 \frac{u_n}{65^n}=
 \bigl(2\cos(nx)+4\cos(ny)\bigr)^2-\left(\frac{2}{65}\right)^n .
\]
The square attains zero along two curves on the torus
(\cref{fig:torus}). In fact the orbit is dense. To see this, write
$\alpha=(1+2i)(2+3i)$ and $\beta=(1+2i)(2-3i)$. If
$(\alpha/\sqrt{65})^h(\beta/\sqrt{65})^k=1$, square the equation and
use $65=(1+2i)(1-2i)(2+3i)(2-3i)$. Comparing the exponents of the
Gaussian primes $1+2i$ and $2+3i$ gives $h+k=h-k=0$.
The density assertion follows from \cref{lem:orbit}. The same calculation
proves nondegeneracy of the four normalized bases, since any torsion
relation gives an exact relation after raising to a power.

Apply \cref{thm:power} to $w_n/65^{n/2}$ with $b=1/5$.
Beyond the returned cutoff we get $w_n^2>(65/25)^n\ge 2^n$.
This reduces the example to a finite calculation. We have not run that
calculation. The point is that the same argument works with an arbitrary
number of phases and without any restrictions on the shape of the zero set.

\subsection{Proof overview}

\paragraph{From an orbit to a cutoff.}
After splitting indices into residue classes and combining equal bases, a
nonzero class, divided by its dominant modulus to the appropriate power,
has the form $S(m)+E(m)$ with $S$ real and $|E(m)|\le A q^m$, $q<1$.
If the dominant sum is negative on an open patch of its orbit closure,
arbitrarily late visits produce negative terms. Otherwise $S(m)\ge0$
everywhere along the orbit. Choosing $q<b<1$ in \eqref{eq:power} then
gives $S(m)>b^m>Aq^m$ beyond a computable point. In \cref{sec:decision}
we recognize the two cases without needing to certify that we have found
every multiplicative relation among the phases.

\paragraph{From a cutoff to one infinite index.}
For a proposed counterexample $m$, the inequality $|S(m)|\le b^m$ is a
finite calculation on algebraic numbers. We search for a contradiction
from this inequality together with $m>0,m>1,\ldots$ in a fixed theory.
Every contradiction uses only finitely many lower bounds. If the search
failed, compactness would supply a single infinite counterexample $H$ in
a countably saturated model (\cref{sec:search}). All the remaining work
is to exclude this one index.

\paragraph{Recovering the individual terms.}
At scale $H$, the internal rationals of logarithmic height $o(H)$ form a field $k$.
The quantities $y_i=z_i^H$ are still units outside a fixed finite set
of primes. Their pairwise quotients are transcendental over $k$.
We construct a derivation $D$ with $Dy_i=\lambda_i y_i$, where the
$\lambda_i$ are distinct and algebraic over $k$. For two terms,
if $F=c_1y_1+c_2y_2$, then
\[
        (\lambda_1-\lambda_2)c_1y_1=DF-\lambda_2 F .
\]
Thus a small $F$ forces a small summand provided that $DF$ cannot be
much larger than $F$. With $s$ terms we recover each $c_i y_i$ from
$F,DF,\ldots,D^{s-1}F$ by inverting a Vandermonde matrix.

\paragraph{Why a logarithmic derivative is small.}
The primes dividing a sum can be unrelated to those dividing its terms.
Requiring $F$ to be a unit outside the original primes would therefore
lose the main case. In \cref{sec:arithmetic,sec:derivation} we construct a
matrix of logarithmic differentials of all the conjugate terms.
Ratios of nonzero maximal minors turn out to be algebraic over $k$.
The resulting logarithmic coordinates are therefore killed by differentiation.
For any nonzero $g$ in the generated field we add charts containing $g$
and retain their gain at the prescribed complex embedding. A separate finite list of charts offsets
the cost of the primes at which an original minor is large. The product
formula leaves only nonnegative contributions, including the one that
bounds $|Dg/g|$. This argument applies successively to $F,DF,\ldots$.
In \cref{sec:inversion} it yields $\log |F|=o(H)$, contradicting
$|F|\le b^H$.

\subsection{Related work}

\paragraph{Relation to our work on the Skolem problem.}
In our companion paper~\cite{JHSkolem} we use proof search to compute
the complete zero set of an integer LRS, allowing repeated roots.
Here we use the same search principle for simple LRS to bound how close
the dominant sum can come to zero, so that we can compare it with the
smaller terms and decide Positivity without invoking the zero-set theorem.

\paragraph{Signs and growth.}
Ouaknine and Worrell proved decidability of Positivity through order
five in general~\cite[Theorem~4.1]{OWlow} and through order nine for simple
sequences~\cite[Theorem~1]{OWsimple}. Their unbounded-order test for
Ultimate Positivity~\cite[Propositions~3.5 and~4.2]{OWultimate} supplies
the starting point for our reduction. The classical arithmetic estimates
include Evertse's theorem on sums of $S$-units~\cite[Theorem~2]{Evertse}.
For qualitative growth bounds see Fuchs and Heintze~\cite[Theorem~6]{FH}
and Karimov et al.~\cite[Theorem~2]{Power}. Noubissie~\cite{Noubissie}
bounds the number of exceptional indices for an integer growth problem.
A bound on their number alone leaves the location of the last exception
undetermined. Effective growth in low-order divergence problems was
studied by Almagor et al.~\cite{Divergence}.

\paragraph{Decidability and verification.}
The role of the prefix can also be seen in verification.
Almagor et al.~\cite{Signs} decide prefix-independent $\omega$-regular
properties of sign sequences of simple LRS. Karimov et al.~\cite[Theorems~3,
4 and~12]{Power} relate growth cutoffs and model checking to Positivity
oracles. In particular, \cref{thm:main} supplies the simple integer
oracle in their result for diagonalizable linear systems over the real
algebraic numbers with semialgebraic partitions. To align the oracle
conventions, if a simple sequence is given by a nonminimal integer
recurrence, pass to the squarefree part of its monic polynomial. This
still annihilates the sequence because its minimal polynomial is squarefree.
A factor $X$ can be removed by checking $u_0$ separately and shifting
once, with an identically zero tail if no factor remains.
The quantifiers change again for robust Positivity, where a neighborhood
of initial states is tested~\cite{Robust}. Our algorithm treats the
specified initial state.

\paragraph{Recent statements and proofs.}
The archive released by Alp\"oge~\cite{Alpoge} states the decision result
and an explicit iterated-exponential cutoff in
\texttt{SkolemProblem.lean}. That archive contains statements without
proofs. Goel gives sign agreement~\cite[Corollary~3.4]{GoelSign} and more
general explicit growth bounds~\cite[Theorem~1.1]{GoelGrowth}, using the
announced effective Subspace Theorem in the general case. Our argument
does not require this announcement and gives no comparable explicit bound.

The two concurrent proofs use different forms of the recent arithmetic
results. The anonymous manuscript~\cite[Theorem~3 and Section~8]{Anon}
allows polynomial coefficients on subdominant terms and applies an
effective truncated Vojta inequality after marking the zero locus.
The argument in~\cite[Lemmas~2.2 and~2.3]{Astra} uses a number-field
Jacobian estimate, distinguishes small support from control at one place,
and descends on the number of terms. We work over $k$, which makes
the logarithmic coordinates constants for differentiation, and recover
all terms by one matrix inversion. The negative-visit bound
in~\cite[Lemma~6.3]{Astra} uses a second proof search. Here the
orbit test is a direct search for one of two finite certificates.

\section{Deciding the sign of a recurrence}\label{sec:decision}

We first prove \cref{thm:main} assuming \cref{thm:power}. The algorithm has two search stages. The first resolves the sign of the dominant part on its
orbit closure. Only when that sign is nonnegative and a smaller exponential
remains do we need the second search, for a cutoff in \eqref{eq:power}.
All its inputs are known before it begins.

\subsection{Exact tests and orbit certificates}

We use effective quantifier elimination for real closed fields
\cite[Section~2.1]{Basu}. For an isolated real root, introduce a variable
satisfying its polynomial and interval conditions. Complex numbers are
pairs of real variables. In this way we can compare real algebraic
numbers, test equality, and compute the four field operations, conjugation
and absolute values. To output the elements of a finite set of algebraic
solutions, enumerate tuples of isolating descriptions, testing uniqueness,
membership and equality by quantifier elimination. Before starting and after each addition,
test whether a further solution exists. For a nonconstant polynomial with algebraic coefficients the roots are
algebraic, as are their real and imaginary parts. Thus the procedure
lists all distinct roots.

We will also use a crude uniform torsion bound. In a field of degree
at most $D$ over $\Q$, any root of unity has order at most
\begin{equation}\label{eq:torsion}
                 L(D)=\sum_{j=1}^D j(2^{D+1}+1)^j .
\end{equation}
Indeed, each power is an algebraic integer of degree at most $D$ with
all conjugates on the unit circle. Its monic minimal polynomial has
integer coefficients of absolute value at most $2^D$, by expansion in
the roots. Counting all roots of the possible polynomials gives
\eqref{eq:torsion}. For finitely many complex algebraic inputs, twice the
product of the degrees in their real and imaginary descriptions bounds
the field degree, by adjoining the components and $i$. We can therefore
test torsion and find its order by checking successive powers.

For $z\in\T^s$, where $\T=\{w\in\C:|w|=1\}$, write
$z^{[m]}=(z_1^m,\ldots,z_s^m)$ and $z^h=\prod_i z_i^{h_i}$ for $h\in\Z^s$.
Set
\[
 \Lambda_z=\{h\in\Z^s:z^h=1\},\qquad
 T_z=\{w\in\T^s:w^h=1\text{ for all }h\in\Lambda_z\}.
\]
The set $T_z$ need not be connected. We include a short proof of the
density statement to make the search independent of quantitative bounds
on a basis of $\Lambda_z$.

\begin{lemma}[Two certificates for the orbit test]\label{lem:orbit}
The closure of $\{z^{[m]}:m\ge a\}$ is $T_z$ for every $a\in\N$.
For algebraic $z$ and a real polynomial $f$ in the real and imaginary
coordinates with real algebraic coefficients, an algorithm returns one of two certificates.
\begin{enumerate}[label=\textup{(\roman*)}]
\item a finite subset of $\Lambda_z$ whose equations on $\T^s$ imply $f\ge0$,
\item a rational $\delta>0$ such that, for any supplied $a\in\N$, one
can find $m\ge a$ with $f(z^{[m]})<-\delta$.
\end{enumerate}
\end{lemma}
\begin{proof}
All orbit points belong to $T_z$. Fix $w\in T_z$ and a positive integer
$k$. For $v\in\T^s$ the Laurent polynomial
\[
 P_k(v)=\prod_{j=1}^s\left(\frac{2+v_j+v_j^{-1}}{4}\right)^k
       =\sum_{h\in[-k,k]^s\cap\Z^s}a_h v^h
\]
has nonnegative coefficients. The central coefficient of each factor is
$4^{-k}\binom{2k}{k}\ge(2k+1)^{-1}$, since it is the largest among $2k+1$
coefficients summing to one. With coordinatewise multiplication, geometric
summation gives
\[
 \lim_{N\to\infty}\frac1N\sum_{m=a}^{a+N-1}P_k(z^{[m]}\bar w)
     =\sum_{h\in\Lambda_z\cap[-k,k]^s}a_h
     \ \ge\ (2k+1)^{-s}.
\]
Indeed, the terms with $z^h\ne1$ have mean zero, and $w^h=1$ for the
others. If $w$ lay outside the closure, one coordinate of each point of
the tail would be at distance at least some fixed $\eta\in(0,2)$ from the
corresponding coordinate of $w$. Since $(2+v+v^{-1})/4=1-|1-v|^2/4$
on $\T$, every summand of the average would be at most
$(1-\eta^2/4)^k$. Taking $k$ large gives a contradiction.

At stage $j=0,1,\ldots$, test all relations in $[-j,j]^s\cap\Z^s$ and
decide whether the equations found imply $f\ge0$ on $\T^s$. Negative
powers are replaced by powers of the conjugate. At the same stage test
whether $f(z^{[j]})<0$. In that case choose $0<\delta<-f(z^{[j]})$
rational. The relatively open set $f<-\delta$ in $T_z$ then meets every
tail, so enumeration from any given $a$ finds the required index.

If $f$ has a negative value on $T_z$, density and continuity ensure success
of the second test. Otherwise the first test succeeds as soon as the box
contains generators of $\Lambda_z$. Every subgroup of $\Z^s$ is finitely
generated, by induction on $s$ using the projection onto the last coordinate
and its kernel. There is no need to detect the stage at which the relations
generate the subgroup.
\end{proof}

\subsection{The decision procedure}

\positivitythm*
\begin{proof}[Proof of \cref{thm:main} assuming \cref{thm:power}]
Let $\lambda_1,\ldots,\lambda_d$ be the distinct, nonzero characteristic
roots. The first $d$ values give an invertible Vandermonde system for the
coefficients of $u_n=\sum_j A_j\lambda_j^n$. This formula holds for all
$n\ge0$ by the recurrence. Uniqueness implies conjugate symmetry of the
coefficients.

\paragraph{Split before choosing the dominant modulus.}
Let $p$ be the least common multiple of the orders of all torsion quotients
$\lambda_i/\lambda_j$ for $i<j$, with $p=1$ if there are none. On the
class $r\in\{0,\ldots,p-1\}$ form
\[
 u_{pm+r}=\sum_{\mu} B_{r,\mu}\mu^m,\qquad
 B_{r,\mu}=\sum_{j:\lambda_j^p=\mu} A_j\lambda_j^r .
\]
Delete all zero coefficients on this class. An empty sum is identically
zero. Two different surviving bases have nontorsion quotient, since any
torsion quotient after powering was already torsion before powering and
would have been killed by $p$.

For a nonempty class let $\rho$ be the largest surviving modulus. Divide
by $\rho^m$ to obtain
\begin{equation}\label{eq:split}
 \rho^{-m}u_{pm+r}
   =\underbrace{\sum_{|\mu|=\rho} B_{r,\mu}(\mu/\rho)^m}_{S(m)}
    +\underbrace{\sum_{|\mu|<\rho} B_{r,\mu}(\mu/\rho)^m}_{E(m)} .
\end{equation}
Each sum is real by conjugate symmetry. If the remainder is nonempty,
choose rationals $q,b,A$ with
\[
 \max_{|\mu|<\rho}|\mu|/\rho<q<b<1,\qquad
 A>\sum_{|\mu|<\rho}|B_{r,\mu}|.
\]
Then $|E(m)|\le A q^m$. With an empty remainder take $A=0$ and $q=1/2$.

\paragraph{Test the dominant sum.}
Write $S(m)=\sum_i c_i z_i^m$ and apply \cref{lem:orbit} to
$f(w)=\RePart\sum_i c_i w_i$. In case (ii) choose $a$ with $Aq^a<\delta$.
The index $m\ge a$ given by that lemma yields $u_{pm+r}<0$.
In case (i) we have $S(m)\ge0$ for every $m$. If $A=0$, this class is
finished. Otherwise record the query $(S,b)$ for \cref{thm:power}.

\paragraph{Bound and inspect the prefix.}
Unless a negative term has already been found, run the recorded queries.
For an answer $M$ choose $t\ge0$ with $A(q/b)^t<1$. For every
$m\ge N_r=\max(M,t)$, nonnegativity of $S$ and \eqref{eq:power} give
\[
       \rho^{-m}u_{pm+r}\ \ge\ S(m)-Aq^m\ >\ b^m-Aq^m\ >0.
\]
Put $N_r=0$ on every class already certified nonnegative. For
$N=p\max_r N_r$ all indices $n\ge N$ are covered. Check $0\le n<N$
by the integer recurrence, reporting any negative index. If none occurs,
return yes. This includes $N=0$.
\end{proof}

\subsection{One squared modulus suffices}\label{sec:batch}

The number of progression classes can be large. The following
normalization isolates how little of \cref{thm:power} is logically needed.
It is a reduction in the number of queries and can increase their size.

\begin{proposition}\label{prop:batch}
Any nonempty finite batch of instances $(S_\ell,b_\ell)$ of
\cref{thm:power} reduces effectively to one instance $(P,1/2)$.
The bases of $P$ generate a torsion-free group, the coefficient at $1$
is $1$, and $P(n)$ is the squared absolute value of a power sum with
algebraic coefficients and unit-modulus bases. Any valid answer for this
instance gives a common cutoff for the batch.
\end{proposition}
\begin{proof}
Let there be $t$ instances. Take a field containing all the bases with
degree bounded by $D$ as above. Choose a positive multiple $p$ of $L(D)!$
so large that $2b_\ell^{2p}<1$ for all $\ell$. The group $\Gamma$ generated
by the $p$th powers of the bases is torsion-free. Indeed, a torsion element
in it is $v^p$ with $v$ already torsion in the field, so $v^p=1$.

Form the product over \emph{all} residues,
\[
        Q(n)=\prod_{\ell=1}^t\prod_{r=0}^{p-1} S_\ell(pn+r).
\]
Each factor has distinct bases and nonzero coefficients. After expansion
and collection at least one term survives. To see this, order the finitely
generated torsion-free abelian group $\Gamma$ by transporting the
lexicographic order from a free abelian basis. The product of the largest
bases in the factors occurs uniquely. No such ordering need be computed.
Write the result as $\sum_j a_j v_j^n$ with distinct $v_j$ and nonzero
$a_j$, and set
\[
   A=\sum_j |a_j|^2,\qquad
   P(n)=\frac{|Q(n)|^2}{A}
       =\sum_{j,k}\frac{a_j\bar a_k}{A}(v_j/v_k)^n .
\]
Only diagonal terms contribute at $1$. Collecting and deleting zero
coefficients gives a valid instance, since all bases lie in $\Gamma$.
The square is that of $|Q(n)/\sqrt A|$.

Choose a rational $B\ge1$ bounding the sum of the absolute coefficients
in each original sum. If $P(n)>2^{-n}$ for $n\ge M$, then
\[
 B^{2(tp-1)}|S_\ell(pn+r)|^2\ \ge\ |Q(n)|^2\ >\ A2^{-n}
\]
for each factor. By exact comparison find $M'\ge M$ with
$(2b_\ell^{2p})^{M'}< A/B^{2(tp-1)}$ for all $\ell$. For $n\ge M'$ the
display gives $|S_\ell(pn+r)|^2>b_\ell^{2pn}\ge b_\ell^{2(pn+r)}$.
Thus $pM'$ works for the whole batch.
\end{proof}

\section{A finite search for a tail bound}\label{sec:search}

The algorithm for \cref{thm:power} enumerates formal proofs. To justify
its output, we need only to interpret a calculation at a \emph{standard}
index correctly. To prove termination, we need a separate estimate at
an \emph{infinite} index. We give the two requirements separately so that
the scope of the arithmetic input is explicit.

\subsection{The search principle}

Write $\mathsf Z$ for ZFC with the Replacement scheme removed, retaining
full Separation and Choice. Work externally in ordinary set theory.
For a model $\mathcal M$ of $\mathsf Z$, a star denotes the external
interpretation of an internal object, for example $\sN$ or $\sQ$.
An element of $\sN$ is \emph{infinite} if it exceeds every standard
integer. An internally finite list may have infinite length in this
sense. A model is countably saturated if every finitely satisfiable
countable type over countably many parameters is realized.

The following special case of the search principle of
\cite[Lemma~2.1]{OAI} records exactly what is enumerated. A bar on a
natural number in a formula denotes its numeral.

\begin{lemma}[Searching for a cutoff]\label{lem:search}
Fix a computably enumerable first-order theory $\Th\supseteq\mathsf Z$
in the language of sets. Suppose a finite input $a$ effectively specifies
a formula $B_a(m)$. Let $D_a\subseteq\N$ be a set with the following
properties.
\begin{enumerate}[label=\textup{(\roman*)}]
\item For each $n\in D_a$, some model of $\Th$ satisfies $B_a(\bar n)$.
\item No countably saturated model of $\Th$ satisfies $B_a(H)$ at any
infinite $H\in\sN$.
\end{enumerate}
Then one can uniformly compute $M\in\N$ with $D_a\cap[M,\infty)=\varnothing$.
\end{lemma}
\begin{proof}
Introduce a new constant $c$ and enumerate finite refutations from
\begin{equation}\label{eq:theory}
 \Th\ \cup\ \{c\in\omega,\ B_a(c)\}
     \ \cup\ \{c>\bar n:n\in\N\}.
\end{equation}
At stage $j$ use the axioms seen in the first $j$ enumeration steps and
check proofs of length at most $j$ in a fixed finite-alphabet coding.
Stop at the first refutation and return one plus the largest $n$ among
the lower bounds used, or zero if none was used. If $m\in D_a$ were at
least this output, interpret $c$ by $\bar m$ in the model from (i).
It satisfies every premise used, which contradicts soundness of the
proof calculus.

If the search never stops, first-order completeness gives a model of
\eqref{eq:theory}. Take a countably saturated elementary extension,
retaining $c$. For completeness, one can take the ultrapower over
$\N$ by a nonprincipal ultrafilter. Truth is determined on a set in the
ultrafilter by induction on formulas, choosing existential witnesses
coordinatewise. For a finitely satisfiable list of formulas with parameters
in the ultrapower, fix representatives for the parameters. The set of
coordinates $j\ge n$ at which the first $n$ formulas are simultaneously
realizable belongs to the ultrafilter. At coordinate $j$, realize the
longest such initial segment of length at most $j$, assigning unused
variables arbitrarily. The resulting sequences realize the full list.
Now the reduct to the original language contradicts (ii) at the element
interpreting $c$.
\end{proof}

\subsection{Fixing the input embedding}\label{sec:embedding}

For the input $a=(c_i,z_i,b)$ of \cref{thm:power} take
$D_a=\{m:|S(m)|\le b^m\}$. The formula $B_a(m)$ requires $m\in\omega$
and asserts the existence of complex pairs $C_i,Z_i$ satisfying all the
given isolating descriptions and
\begin{equation}\label{eq:bad}
  \left(\RePart\sum_i C_i Z_i^m\right)^2+
  \left(\operatorname{Im}\sum_i C_i Z_i^m\right)^2\le (b^m)^2 .
\end{equation}
A power is specified by a table of length $m+1$ starting at $1$ and
repeatedly multiplying by the given base. All tests use rational data.
In particular the formula has no predicate for standardness, heights,
or derivations.

Let $K\subset\C$ be a standard finite Galois extension of $\Q$ containing
$i$ and all roots of the description polynomials. By the primitive element theorem and scaling by a nonzero integer,
we can present it by an integral primitive element $\theta$ with monic irreducible polynomial $P\in\Z[T]$,
and write $\sK=\sQ[T]/(P)$. We use the same letters for standard field
elements and their copies in the power basis. The facts about preservation of
this presentation inside the model are proved in \cref{app:local}.

\begin{lemma}[Interpretation of the data]\label{lem:embedding}
In every model of $\mathsf Z$ there is an internal $\sQ$-embedding
$\iota:\sK\to\sC$ that preserves complex conjugation on standard elements
and the order on $K\cap\R$. In this embedding the unique pairs allowed
in \eqref{eq:bad} are $C_i=\iota(c_i)$ and $Z_i=\iota(z_i)$.
In particular $|Z_i|=1$. For each standard $n$, the model satisfies
$B_a(\bar n)$ exactly when $n\in D_a$.
\end{lemma}
\begin{proof}
Put $F=K\cap\R$ and choose an integral primitive element $\gamma$ of $F$.
Fix a rational isolating interval for $\gamma$ as a root of its minimal
polynomial. The internal real field is real closed, since the usual
construction by Dedekind cuts proves the intermediate value property for
polynomials and gives positive square roots. Consequently every fixed
rational sentence of ordered fields true in $\R$ is true in $\sR$, by
real closed field quantifier elimination. This applies to existence and
uniqueness of the isolated root $\gamma'$ and, separately for each
standard rational polynomial $q$, to the sign of $q(\gamma')$.
By \cref{lem:field}, the minimal polynomial remains irreducible over
$\sQ$. Hence sending $\gamma$ to $\gamma'$ defines an internal embedding
of $\mathord{{}^*}F$ preserving the signs of all standard elements.

Since $K=F(i)$, the rational change of basis between the power basis of
$K$ and the basis consisting of the powers of $\gamma$ and $i$ times
those powers remains invertible internally. Extend the embedding by
sending $i$ to the internal imaginary unit. It respects real and imaginary
parts, so the images satisfy their descriptions. Uniqueness follows
from the same rational sentences, even for a multiple root. The identities
$z_i\bar z_i=1$ are preserved. At a standard index $n$ all powers are
finite standard products, and the difference of the sides in
\eqref{eq:bad} is the image of an element of $F$. Its sign, including
equality, is preserved.
\end{proof}

The real closed field argument here only concerns fixed finite formulas.
It gives no comparison of the two sides of \eqref{eq:bad} at an infinite
index. We now specify the input used to obtain that comparison.

\section{The arithmetic inequality and the height scale}\label{sec:arithmetic}

Our arithmetic input is an inequality over rational places. The terms in
a power sum lie in a number field, and the desired lower bound is at
one chosen embedding. We first state the rational inequality and then
formulate the local assertion that will bridge this gap.

\subsection{Algebraic charts}

Let $H\in\sR$ exceed every standard integer. The notation $O(H)$ means
bounded in absolute value by a standard multiple of $H$. A quantity is
$o(H)$ if its absolute value is less than $\varepsilon H$ for every
standard rational $\varepsilon>0$. For an internal rational $a/b$ in
lowest terms, $b>0$, put $h(a/b)=\log\max(|a|,b)$. Define
\[
 k=\{u\in\sQ:h(u)=o(H)\},\qquad L=\{u\in\sQ:h(u)=O(H)\}.
\]
Both are external fields, since taking a reciprocal preserves height and
a sum or product has height at most the sum of the heights plus $\log 2$.
Throughout, $S$ denotes an internally finite set of rational places
containing $\infty$. Write
\[
                  s(S)=\sum_{p\in S\setminus\{\infty\}}\log p .
\]
At a prime $p$ the normalization is $|p|_p=p^{-1}$.

Fix a standard positive integer $r$, algebraically independent
$x_1,\ldots,x_r\in L$ over $k$, and an external finite extension
$E/k(x_1,\ldots,x_r)$ in the internal algebraic closure $\Omega$ of
$\sQ$. Write $\partial_j$ for the extension to $E$ of the coordinate
derivation over $k$. Such extensions exist and are unique in characteristic
zero. For an algebraic generator $u$ with minimal polynomial $A$ the only
possible value is $-(\partial_j A)(u)/A'(u)$, differentiating the
coefficients in the numerator. This value makes the derivation on the
polynomial ring preserve the defining ideal, so it descends to the
extension. In particular every element algebraic over $k$ is killed.

A chart is a tuple $f=(f_1,\ldots,f_r)\in(E^\times)^r$ with
\begin{equation}\label{eq:jacobian}
 J_f=\det\left(\frac{\partial_j f_i}{f_i}\right)_{i,j=1}^r\ne0 .
\end{equation}
This determinant is the coefficient of $\mathrm dx_1\wedge\cdots\wedge
\mathrm dx_r$ in $\dlog f_1\wedge\cdots\wedge\dlog f_r$ over $k$.

\begin{arithinput}[OpenAI, algebraic charts]\label{in:charts}
There is a fixed recursive theory $\Th\supseteq\mathsf Z$ in the
first-order language of sets, having a model, with the following property.
In every countably saturated model of $\Th$, at every scale $H$ as above,
take any $r,x,E$ as above and any nonempty standard finite list
$\mathcal F$ of charts in that common extension. Let $S$ contain all primes
where some $x_j$ is nonintegral and satisfy $s(S)=O(H)$. For any internal
family of extensions to $\Omega$ of the absolute values at $v\in S$,
\begin{equation}\label{eq:input}
             \sum_{v\in S}\log\max_{f\in\mathcal F}|J_f|_v
                   \ \le\ s(S)+o(H).
\end{equation}
\end{arithinput}

\paragraph{Precise source and interpretation.}
In the December 11 version of~\cite{OAI}, Section~2.1 specifies $\Th$ as
ZFC with Replacement restricted to $\Sigma_{1000}$ formulas of the
L\'evy hierarchy, together with one arithmetic obstruction sentence
(Theorem~3.1 with the sufficient bounds of Lemma~5.4). It gives the
recursiveness and a rank-initial model of that theory. Section~2.3 fixes
an arbitrary countably saturated model and an arbitrary unlimited scale.
The inequality is (8.1) there, with the conventions of Definition~8.1.
Proposition~8.3 gives it for generated charts. The paragraph following
the proof of Lemma~8.6 on page~57 extends it to all algebraic charts.
We use these intermediate results as given, including the arithmetic
obstruction underpinning the theory.

To obtain the displayed form, identify $k(X)$ with $k(x)$ by $X\mapsto x$.
Algebraic independence makes this an isomorphism. The inclusion of $E$
into $\Omega$ supplies the allowed external evaluation, and uniqueness
of extension identifies the two derivations in each coordinate.
The list of evaluated determinants is a standard finite tuple of internal
numbers, so the sum in \eqref{eq:input} is internal. Neither the field $k$
nor its derivations need be internal. The input places no condition on
the primes dividing the values of the $f_i$.

\subsection{A local estimate for sums}

Fix a standard finite Galois number field $K$ as in \cref{sec:embedding}.
Choose an internal complex embedding $\iota$ and identify $\sK$ with
its image in the field $\Omega$ of internal complex algebraic numbers.
The notation $|\cdot|_\infty$ henceforth means this particular modulus.
Write
\[
 C=\{u\in\sK:u\text{ is algebraic over } k\}.
\]
In this definition and in our external field extensions, algebraicity
means an equation of standard finite degree. By contrast, an element
of $\Omega$ may have nonstandard degree over the internal rationals.
For each $c\in C^\times$ one has
\begin{equation}\label{eq:constants}
                       \log|c|_\infty=o(H).
\end{equation}
In fact for a root of a monic polynomial of degree $e$ with coefficients
$c_j\in k$ below the leading term, if $|c|_v>1$, then
$|c|_v\le e\max_{j<e}|c_j|_v$ at any extension of any rational place.
Since $\log\max(1,|c_j|_v)\le h(c_j)$, applying this to $c$ and $c^{-1}$
proves \eqref{eq:constants} and the same estimate at finite places.

We consider standard finite lists $y_1,\ldots,y_t\in(\sK)^\times$,
$t\ge1$, subject to two conditions.
\begin{enumerate}[label=\textup{(\alph*)}]
\item All rational coordinates of the $y_i$ in the power basis of $K$
belong to $L$.
\item There is an internally finite $S_0$ with $s(S_0)=o(H)$ such that
$|y_i|_p=1$ at every internal extension to $\sK$ of every finite place
$p\notin S_0$, for all $i$.
\end{enumerate}
Condition (b) bounds the primes in the support, counting each only once.
It permits very large powers of a fixed set of primes.

\begin{proposition}[Noncancellation at the chosen embedding]\label{prop:local}
Assume \eqref{eq:input} for all the indicated data at this model and
scale. If \textup{(a)} and \textup{(b)} hold and $y_i/y_j\notin C$
for $i\ne j$, then for all $a_1,\ldots,a_t\in C^\times$,
\begin{equation}\label{eq:local}
 F=\sum_{i=1}^t a_i y_i\ne0,\qquad
       \log|F|_\infty=\max_i\log|y_i|_\infty+o(H).
\end{equation}
\end{proposition}

We prove \cref{prop:local} in the next two sections. The upper bound in
\eqref{eq:local} follows from \eqref{eq:constants}. For the lower bound
we will need control on logarithmic derivatives of $F$ although condition
(b) is imposed only on its summands.

\section{A derivation at a prescribed embedding}\label{sec:derivation}

Continue with the model, scale and embedding of \cref{prop:local}.
Put $G=\Gal(K/\Q)$, $d=|G|$, and list all conjugates $\sigma y_i$ as
$z_1,\ldots,z_\ell$, retaining repetitions. We reserve these labels for
the conjugates until the end of this section. We will
use the symmetry of this list to apply the rational-place inequality
once for each function being differentiated.

\begin{proposition}[Simultaneous diagonalization]\label{prop:derivation}
Assume \eqref{eq:input} at the given model and scale for all the
indicated data. Under \textup{(a)} and \textup{(b)} of \cref{sec:arithmetic},
there is a $C$-linear derivation $D$ of $E'=C(z_1,\ldots,z_\ell)$ such that
\begin{align}
  Dy_i&=\lambda_i y_i,\qquad \lambda_i\in C,\qquad
     \lambda_i=\lambda_j\ \Longleftrightarrow\ y_i/y_j\in C,
       \label{eq:eigen}\\
  \log\max(1,|Dg/g|_\infty)&=o(H)
       \qquad\text{for every }g\in(E')^\times .
       \label{eq:dlog}
\end{align}
The derivation is chosen before $g$. The error in \eqref{eq:dlog} may
depend on $g$.
\end{proposition}

\subsection{The matrix of logarithmic differentials}

Let $a$ be the list of rational power-basis coordinates of all the $y_i$. The
matrix $((\sigma\theta)^j)_{\sigma\in G,\,0\le j<d}$ takes coordinates
to conjugate values. Its determinant has square $\disc P$, so
\begin{equation}\label{eq:E}
         E=k(K,a)=k(K,z_1,\ldots,z_\ell),\qquad E'=EC .
\end{equation}
All elements of $E$ have coordinates in $L$. Indeed, the multiplication
table is rational and inversion uses a nonsingular linear system over
$L$. Outside $S_0$ and the prime divisors of $\disc P$, both the matrix
and its inverse have integral entries at every extension of the place.
The conjugates of each $z_i$ are units there by (b). Applying the inverse
matrix to each such column shows that every $z_i$ has $p$-integral
rational coordinates there, as does each $y_i$.

Choose a maximal algebraically independent sublist $x=(x_1,\ldots,x_r)$
of $a$ over $k$. Then $E/k(x)$ is finite and $E'/E$ is algebraic.
If $r=0$, then $E'=C$ and the zero derivation suffices. Suppose $r\ge1$.
Extend the $\partial_j$ of \cref{sec:arithmetic} uniquely to $E'$ by
compatibility on finite subextensions. For $g\in(E')^\times$ put
\[
       b(g)=(\partial_1g/g,\ldots,\partial_rg/g),\qquad
       B=\begin{pmatrix} b(z_1)\\ \vdots\\ b(z_\ell)\end{pmatrix}.
\]
The matrix $B$ has rank $r$. In fact each $x_j$ is a $K$-linear
combination of the $z_i$, so the rows $z_i b(z_i)$ span the coordinate
vectors obtained by differentiating the $x_j$.

Let $\mathcal I$ index the nonsingular $r$-row submatrices $B_I$,
with rows in increasing order. Fix $I_0\in\mathcal I$ and write
\[
    J_I=\det B_I,\qquad J_0=J_{I_0},\qquad u(g)=b(g)B_{I_0}^{-1}.
\]
Replacing row $j$ in $B_{I_0}$ by $b(g)$ gives determinant $J_0u_j(g)$.
In particular, $u_j(y_i)$ is zero or a signed ratio $J_I/J_0$.
The two different bounds we need can now be stated precisely.

\begin{lemma}[Global ratios and a local row]\label{lem:row}
For every $I\in\mathcal I$ the ratio $J_I/J_0$ belongs to $C$. For
every $g\in(E')^\times$ and $1\le j\le r$ we have
\[
                     \log\max(1,|u_j(g)|_\infty)=o(H).
\]
\end{lemma}

\begin{proof}[Proof of \cref{prop:derivation} assuming \cref{lem:row}]
Let $D_j=\sum_{h=1}^r(B_{I_0}^{-1})_{hj}\partial_h$, so
$D_jg/g=u_j(g)$. Each $D_j$ kills $C$. By the first part of
\cref{lem:row}, the vectors $u(y_i)$ belong to $C^r$.
Two coincide precisely when the quotient of the corresponding $y_i$
is killed by every $\partial_h$. This happens exactly for quotients in
$C$. Indeed, if a quotient were transcendental over $k$, we could include
it in a transcendence basis of $E/k$ and differentiate with respect to
it. The resulting derivation on $E$ is an $E$-linear combination of
the $\partial_h$, as is seen by matching their values on $x$ and using
uniqueness of algebraic extension. It takes value one on the quotient.

Choose a standard positive integer $n$ such that the vector
$(1,n,\ldots,n^{r-1})$ separates all distinct rows $u(y_i)$ by dot
product. Each distinct pair excludes at most $r-1$ values. Then
$D=\sum_j n^{j-1}D_j$ has the eigenvalues in \eqref{eq:eigen}.
The second part of \cref{lem:row} and the triangle inequality give
\eqref{eq:dlog}, since $r$ and $n$ are standard.
\end{proof}

\subsection{The primes at which a minor is large}\label{sec:primes}

The main difficulty in applying \eqref{eq:input} is the term $s(S)$ on
the right. We can afford to include the support of the $z_i$. But the
primes needed to account for the denominators of the $J_I$ may cost
$O(H)$, when we can tolerate only $o(H)$. We now produce, at each
new prime $p$, an extra factor of at least $p$ inside the maximum on
the left. The same finite list of charts works for all such primes.

For each $I\in\mathcal I$, the tuple $z_I=(z_{I_1},\ldots,z_{I_r})$ is
algebraically independent over $k$. Otherwise differentiate a relation
of least total degree. At least one formal partial derivative is nonzero
in characteristic zero and cannot vanish at $z_I$ by minimality. The
chain rule would give a nontrivial dependence among the rows of $B_I$.
Thus $z_I$ is a transcendence basis of $E/k$. Choose a relation
\begin{equation}\label{eq:relation}
        \sum_{j=0}^{e_I} A_{Ij}(z_I) J_I^j=0,\qquad
        A_{Ij}\in k[T_1,\ldots,T_r],\quad e_I\ge1,\quad
        A_{I e_I}\ne0 .
\end{equation}
Such a relation exists by clearing denominators over $k(z_I)$.

Enlarge $S_0$ to $S_1$ by adding primes dividing $\disc P$, all numerator
and denominator primes of nonzero coefficients in \eqref{eq:relation}
for all $I$, and all primes up to the largest total degree of a leading
polynomial $A_{I e_I}$. We still have $s(S_1)=o(H)$, since the
sum of the logarithms of the prime divisors of the numerator and
denominator of a rational is at most twice its height. In particular
$S_1$ contains all denominator primes of $x$.
Enlarge $S_1$ further to $U$ by adding the denominator primes of the
coordinates of $J_I$ and $J_I^{-1}$ for every $I$. Then $s(U)=O(H)$
by \eqref{eq:E}. Every $J_I$ is a unit outside $U$ at every extension.

All these sets are internally finite. Each is formed from internal
integers in a standard finite tuple, even when some individual integer has
many prime divisors. Choose an internal family of absolute values on
$\Omega$ for $v\in U$ using \cref{lem:places}, with the specified complex
modulus at infinity. Put
\[
          M_v=\max_{I\in\mathcal I}|J_I|_v,\qquad
          S=S_1\cup\{p\in U\setminus S_1:M_p>1\}.
\]
These maxima and the set $S$ are internal as well.

\begin{lemma}[Extra factor at each new prime]\label{lem:extra}
There is a standard finite list $\mathcal F$ of charts in $E$ containing
the original $z_I$, $I\in\mathcal I$, such that
\[
                  \max_{f\in\mathcal F}|J_f|_p\ge pM_p
                         \qquad(p\in S\setminus S_1).
\]
\end{lemma}
\begin{proof}
At such a prime choose $I$ attaining $M_p$. The coefficients evaluated
in \eqref{eq:relation} are $p$-integral. If the leading one were a unit,
the top term would strictly dominate every other term since $|J_I|_p>1$.
Hence $|A_{I e_I}(z_I)|_p<1$.

Choose a monomial of highest total degree in $A_{I e_I}$. Differentiate
successively according to its multi-index. The last polynomial is a unit
constant, since all other monomials disappear, the chosen coefficient
is a unit and the degree is less than $p$. Every intermediate value is
integral. Just before the first unit value there is a polynomial $R$
and a coordinate $j$ with
\[
                0<|R(z_I)|_p\le p^{-1},\qquad
                |R_{T_j}(z_I)|_p=1 .
\]
Here $R_{T_j}$ is the formal partial derivative. Nonvanishing follows
from independence of $z_I$. The step from $<1$ to $\le p^{-1}$ uses
\cref{lem:step}, since the coordinates of each $z_i$ are $p$-integral
and $p\nmid\disc P$.

Replace the $j$th entry of $z_I$ by $R(z_I)$. The logarithmic
Jacobian becomes
\begin{equation}\label{eq:replacement}
                 J_I\,\frac{z_{I_j}R_{T_j}(z_I)}{R(z_I)} .
\end{equation}
Indeed, in the chain rule expansion every other row already occurs in
the determinant. As $|z_{I_j}|_p=1$, this proves the desired gain.
Take the union of the original charts and all replacements using every
partial derivative of each leading polynomial, including order zero,
and every possible row, discarding zero entries and zero determinants.
Only standard finitely many derivatives are nonzero. This constructs a
single list without having to choose an internal function of the prime.
\end{proof}

\subsection{Extracting both bounds from the same inequality}

\begin{proof}[Proof of \cref{lem:row}]
Fix $g\in(E')^\times$. Enlarge $\mathcal F$ by the charts obtained
from $z_{I_0}$ by replacing one entry with $g$, retaining the nonzero
determinants $J_0u_j(g)$. They all lie in the common finite extension
$E(g)/k(x)$ because $E'/E$ is algebraic. At finite places keep only the
old maxima and the gains of \cref{lem:extra}. At infinity retain also
the new determinants. More precisely, define
\[
 W_p=M_p\quad(p\in U,\ p<\infty),\qquad
 W_\infty=\max\bigl(M_\infty,\max_{1\le j\le r}|J_0u_j(g)|_\infty\bigr).
\]
Applying \eqref{eq:input} on $S$ to the enlarged list gives
\[
   \sum_{v\in S}\log W_v+\sum_{p\in S\setminus S_1}\log p
               \ \le\ s(S)+o(H).
\]
The second sum cancels $s(S)-s(S_1)$. Moreover $\log W_p\le0$ on
$U\setminus S$, so
\begin{equation}\label{eq:sumW}
                       \sum_{v\in U}\log W_v\le o(H).
\end{equation}
No prime has been added on account of $g$.

We now use the full list of conjugates. Every $\sigma\in G$ preserves
$E$ and fixes $k(x)$ pointwise. On $E$ we have
$\sigma\partial_j\sigma^{-1}=\partial_j$, by uniqueness of extension
from $k(x)$. Thus $\sigma$ permutes the rows of $B$ and takes each
$J_I$ to another such minor up to sign. In particular
\[
                |\sigma J_I|_v\le M_v\le W_v
                   \qquad(\sigma\in G,\ v\in U).
\]
The product $\prod_{\sigma\in G}\sigma J_0$ is a nonzero internal rational
by the norm identity of \cref{lem:field}. It is a unit away from $U$.
The rational product formula, obtained by internal factorization of the
numerator and denominator, gives
$\sum_{v\in U}\sum_{\sigma\in G}\log|\sigma J_0|_v=0$.
Subtracting from $d$ times \eqref{eq:sumW} yields
\begin{equation}\label{eq:nonnegative}
      0\ \le\ \sum_{v\in U}\sum_{\sigma\in G}
                \log\frac{W_v}{|\sigma J_0|_v}\ \le\ o(H).
\end{equation}
Every summand is nonnegative. Keeping just $v=\infty$ and the identity
automorphism gives
\[
    \log\max(1,|u_j(g)|_\infty)
         \le \log\frac{W_\infty}{|J_0|_\infty}=o(H),
\]
the local conclusion.

For the global conclusion, put $w=J_I/J_0$. By \eqref{eq:nonnegative},
\[
   \sum_{v\in U}\sum_{\sigma\in G}
       \log\max(1,|\sigma w|_v)=o(H).
\]
The monic polynomial $\prod_{\sigma\in G}(T-\sigma w)$ has internal
rational coefficients. At $v$ each coefficient has absolute value at
most $\prod_\sigma\max(1,|\sigma w|_v)$, with an extra factor $2^d$
allowed at infinity. Outside $U$ the coefficients are integral.
For an internal rational $a$, reducing the fraction gives
$h(a)=\sum_v\log\max(1,|a|_v)$, also when $a=0$. Thus all these coefficients lie
in $k$, proving $w\in C$.
\end{proof}

The distinction between the two uses of \eqref{eq:nonnegative} is
essential. The original rows give global information because they occur
with all their conjugates. For a new row we need just one nonnegative
summand, even if $g$ has large support or other conjugates of large size.

\section{Recovering the summands and computing the cutoff}\label{sec:inversion}

We first invert the derivatives in \cref{prop:derivation}. This gives a
local statement about an entire span of small-support elements. We then
check that the powers at an infinite index satisfy its hypotheses.

\subsection{Vandermonde inversion}

\begin{proof}[Proof of \cref{prop:local}]
Let $D$ be given by \cref{prop:derivation}. Put $F_j=D^j F$ for
$0\le j<t$, with $F_0=F$. Since $D$ kills both $a_i$ and $\lambda_i$,
we obtain the identity
\begin{equation}\label{eq:vandermonde}
 \begin{pmatrix}F_0\\ F_1\\ \vdots\\ F_{t-1}\end{pmatrix}
 =
 \underbrace{\begin{pmatrix}
  1&\cdots&1\\
  \lambda_1&\cdots&\lambda_t\\
  \vdots&&\vdots\\
  \lambda_1^{t-1}&\cdots&\lambda_t^{t-1}
 \end{pmatrix}}_{V}
 \begin{pmatrix}a_1y_1\\ a_2y_2\\ \vdots\\ a_ty_t\end{pmatrix}.
\end{equation}
For $t=1$ take $V=(1)$. The assumption on quotients and
\eqref{eq:eigen} make the eigenvalues distinct. Thus $V$ is invertible
over $C$. If $F=0$, every derivative vanishes and \eqref{eq:vandermonde}
contradicts $a_i y_i\ne0$.

For $0\le j<t-1$ put $B_j=\max(1,|F_{j+1}/F_j|_\infty)$ when
$F_j\ne0$, and $B_j=1$ otherwise. In the latter case $F_{j+1}=0$ as
well. By \eqref{eq:dlog}, $B=\prod_{j=0}^{t-2}B_j$ satisfies
$\log B=o(H)$ and $\max_j|F_j|_\infty\le B|F|_\infty$, with empty
product one. If $A$ is the maximum of $1$ and the absolute values of
the entries of $V^{-1}$, then $\log A=o(H)$ by \eqref{eq:constants}.
Inverting \eqref{eq:vandermonde} gives
\[
       \max_i |a_i y_i|_\infty\le tAB|F|_\infty,\qquad
       |F|_\infty\le t\max_i|a_i y_i|_\infty .
\]
Since $t$ is standard and $\log|a_i|_\infty=o(H)$ for each $i$,
taking logarithms proves \eqref{eq:local}.
\end{proof}

\subsection{Powers at an infinite index}

From now on $H\in\sN$ is infinite and is also the height scale. A power
$\alpha^H$ is formed \emph{internally} in $\sK$. An external derivation
need not obey a power rule with this exponent. We will use the derivation
only after the powers have been formed.

\begin{lemma}[Separation of powers]\label{lem:powers}
For any standard $\alpha\in K^\times$ the element $\alpha^H$ satisfies
\textup{(a)} and \textup{(b)} of \cref{sec:arithmetic}, with $S_0$ the
copy of a standard finite set. If $\alpha$ is not a root of unity,
then $\alpha^H\notin C$.
\end{lemma}
\begin{proof}
Write the matrix of multiplication by $\alpha$ in the power basis
as $B/D_0$ with $B$ an integer matrix and $D_0$ a positive integer.
Choose a standard integer $A$ bounding $D_0$ and every absolute row sum
of $B$. The coordinates of $\alpha^H$ have denominator dividing $D_0^H$
and numerators before reduction bounded by $A^H$, by internal induction.
Their heights are at most $H\log A$. Outside the denominator primes
of the coordinates of $\alpha$ and $\alpha^{-1}$, both elements have
absolute value at most one, since $\theta$ is integral. Thus every
power is a unit there.

Suppose $\alpha^H\in C$. Every $(\sigma\alpha)^H=\sigma(\alpha^H)$ is
then algebraic over $k$, since $\sigma$ fixes $\sQ$. By the root bound
in \cref{sec:arithmetic}, at every chosen extension of a rational place
we have
\begin{equation}\label{eq:allsmall}
                 \log\max(1,|(\sigma\alpha)^H|_v)=o(H).
\end{equation}
We show that a nontorsion $\alpha$ violates this estimate already at
one standard place.

Write $\prod_{\sigma\in G}(T-\sigma\alpha)=T^d+\sum_{j=1}^d e_j T^{d-j}$
over $\Q$. If some $e_j$ is nonintegral, choose a standard prime $p$
dividing its reduced denominator. At any extension supplied by
\cref{lem:places}, the ultrametric inequality gives
\[
                 p\le |e_j|_p\le\max_{\sigma\in G}|\sigma\alpha|_p^j .
\]
Taking $H$th powers contradicts \eqref{eq:allsmall}.

Otherwise $\alpha$ is an algebraic integer. If all its ordinary complex
conjugates had modulus at most one, each positive power would be a root
of a monic integer polynomial of degree $d$ with coefficients bounded
by $2^d$, by taking the product over $G$. Only finitely many roots
are possible. Two powers would coincide, contrary to nontorsion.
Thus some conjugate has modulus greater than a standard rational
$\eta>1$. The assertion that the displayed rational polynomial has
a complex root of modulus greater than $\eta$ is a fixed sentence over
the reals. It holds internally as in \cref{lem:embedding}. The polynomial
splits there with roots exactly the $\sigma\alpha$, so one of their
$H$th powers has log modulus exceeding $H\log\eta$ at the chosen
embedding. This again contradicts \eqref{eq:allsmall}.
\end{proof}

\subsection{Termination of the search}

\powerthm*
\begin{proof}
Fix the theory of \cref{in:charts} once, before receiving the coefficients,
bases or $b$. Use \cref{lem:search} with the formula \eqref{eq:bad}.
Since the theory has a model, \cref{lem:embedding} verifies condition (i).

For (ii), fix a countably saturated model, an infinite index $H$ and
the embedding of \cref{lem:embedding}. By \cref{lem:powers}, the $y_i=z_i^H$
have coordinates in $L$ and are units outside a fixed finite set of primes.
Applying the same lemma to each nontorsion quotient $z_i/z_j$ gives
$y_i/y_j\notin C$.

All $c_i$ lie in $C^\times$, being standard algebraic numbers.
The inequality in \cref{in:charts} holds in our model at scale $H$.
Hence \cref{prop:local} gives
\[
 \sum_i c_i y_i\ne0,\qquad
       \log\left|\sum_i c_i y_i\right|_\infty
          =\max_i\log|y_i|_\infty+o(H)=o(H).
\]
The last equality uses $|\iota(z_i)|=1$ and internal exponentiation.
Since $\log(1/b)\ge1-b>0$, the log modulus is strictly larger than
$-(1-b)H\ge H\log b$. This contradicts \eqref{eq:bad} and establishes
(ii). The search returns a valid $M$ including its endpoint.
\end{proof}

This completes the proof of \cref{thm:main}. The procedure never needs
to compute the field $k$, the derivation, or the error in
\eqref{eq:input}. The fixed axiom enumerator and the finite algebraic
description of a possible bad index suffice.

\section{Scope and quantitative questions}\label{sec:conclusion}

The direct algorithm for simple recurrences in \cref{sec:decision} needs
a growth cutoff only on classes for which the
dominant sum is nonnegative and some smaller root survives. In fact the
dominant sum in every such query has a positive constant term. To see
this, let $B=\sum_i |c_i|$. Since $0\le S(m)\le B$, we have
$|S(m)|^2\le B S(m)$. Taking Ces\`aro means and summing geometric
progressions gives
\[
             0<\sum_i |c_i|^2\le B\sum_{i:z_i=1} c_i .
\]
The diagonal terms are the only surviving terms on the left because the
bases are distinct. Thus exactly one base is $1$, its coefficient is
positive, and nondegeneracy excludes $-1$. The other terms occur in
conjugate pairs. By \cref{prop:batch} even these special queries can be
combined into one normalized square.

\paragraph{Quantitative bounds.}
Fix a proof calculus and encode each real algebraic component by its
primitive minimal polynomial with positive leading coefficient and the
index of the root in increasing order. The isolating intervals can be
recovered by a fixed enumeration. For the normalized squares of
\cref{prop:batch}, is the length of the shortest refutation in
\eqref{eq:theory} bounded by an elementary function of this binary input
length? An elementary bound on the cutoff alone would already be of
interest. The cost of expanding the product
in \cref{prop:batch} is a separate issue. Even the torsion bound in that construction can make the expansion
impractical.

\paragraph{Repeated roots.}
Simplicity enters \eqref{eq:split} through the constant coefficients.
With a repeated dominant root, division by the dominant exponential and
the largest power of $m$ can leave an error of order $1/m$. The lower
bound $b^m$ for a fixed $b<1$ does not control an error of this size.
This is precisely where the sign argument stops. The approximation
obstructions for general recurrences of order six in~\cite{OWlow}
illustrate the difficulty of this regime.

\paragraph{Use of AI and scope of verification.}
GPT-6.3 Astra produced the core proof of \cref{thm:main}. We also used
AI tools to explore mathematical approaches, check intermediate arguments,
and prepare the manuscript. We take responsibility for the mathematical
claims and their presentation. We rely on the arithmetic results of
OpenAI~\cite{OAI} specified in \cref{in:charts}. We have not independently
reproved those results or formally verified this manuscript.

\begingroup
\linespread{0.96}\small
\let\originalbibliography\thebibliography
\renewcommand{\thebibliography}[1]{\originalbibliography{#1}%
  \setlength{\itemsep}{1pt}\setlength{\parsep}{0pt}}
\bibliographystyle{alpha}
\bibliography{refs}
\endgroup
\clearpage
\appendix
\crefalias{section}{appendix}
\section{Fixed fields and finite places in the model}\label{app:local}

We give the algebraic details used in \cref{sec:embedding,sec:primes}.
A model of $\mathsf Z$ admits induction for arbitrary formulas by
Separation on $\omega$. Tables with values in a fixed set $A$ can be
coded in $\mathcal P(\omega\times A)$. Recursion in $A$ can therefore
be performed by taking the graph defined by its unique finite initial
segments. Polynomials, matrices, sequences, their quotients and the
function spaces used below require only fixed finite iterations of these
constructions. Thus the internal arguments apply also to primes and table
lengths larger than all standard integers. We suppress stars when reasoning
entirely inside the model.

\begin{lemma}[Fixed field presentations]\label{lem:field}
A standard monic irreducible polynomial $P\in\Z[T]$ stays irreducible
over $\sQ$. For a standard Galois field $K=\Q(\theta)$ presented by $P$,
the automorphisms in $G=\Gal(K/\Q)$ give all internal automorphisms of
$\sK$ over $\sQ$. For $w\in\sK$ the polynomial
$\prod_{\sigma\in G}(T-\sigma w)$ is the characteristic polynomial of
multiplication by $w$ over $\sQ$.
\end{lemma}
\begin{proof}
By Gauss's lemma an internal monic factorization would have integral
coefficients. Indeed the product of primitive polynomials stays primitive
by reduction modulo each prime. Choose $\deg P+1$ distinct standard
integers avoiding the zeros of $P$. The value of either factor at each
such point is an internal integer divisor of a nonzero standard integer.
It must be standard, since a fixed finite interval of integers acquires
no new elements. Interpolation makes both factors standard, contradicting
irreducibility.

All the roots of $P$ in the Galois case are given by fixed rational
polynomials in $\theta$. The identities exhibiting these distinct roots
are preserved under the power-basis construction. They give all possible
images of $\theta$. Finally evaluation at them diagonalizes the
multiplication matrix by the invertible Vandermonde matrix, proving
the characteristic polynomial assertion.
\end{proof}

\begin{lemma}[Choice of absolute values]\label{lem:places}
For any internal prime $p$ the rational $p$-adic absolute value extends
internally to the field $\Omega$ of internal complex algebraic numbers.
One can make these choices as an internal family for an internally finite
set of primes. All such extensions are nonarchimedean, and an integral
primitive element $\theta$ has $|\theta|_p\le1$.
\end{lemma}
\begin{proof}
Work inside the model. The complex algebraic numbers form an algebraic
closure of $\Q$. Indeed, the complex roots of a polynomial with algebraic
coefficients are algebraic by the tower law. The fundamental theorem of
algebra here uses only compactness of a closed disk and finite polynomial
operations. A nonconstant polynomial attains a global minimum of its
modulus on a sufficiently large disk. At a nonzero minimum value, divide
by that value and expand in the displacement $z$ as
$1+az^j+O(|z|^{j+1})$ with $a\ne0$. Write $j=2^h d_0$ with $d_0$ odd
and obtain $\zeta^{2^h}=i$ by successive complex square roots. The $j$th
powers of $1,\zeta,\zeta^2,\zeta^3$ run through $1,-1,i,-i$ in some
order. Choose one of these directions $u$ with $\RePart(au^j)<0$.
At $z=tu$ the squared modulus is
$1+2t^j\RePart(au^j)+O(t^{j+1})<1$ for small positive $t$, a contradiction.

We first extend the absolute value to any finite extension of $\Q$. Write the latter using a primitive element and take
an irreducible factor of its minimal polynomial over $\Q_p$. The
corresponding finite extension $B$ of $\Q_p$ admits an embedding of the
original field. For $e=[B:\Q_p]$, set
\[
            N(u)=|\det(m_u:B\to B)|_p^{1/e},
\]
where $m_u$ is multiplication by $u$. This function is multiplicative,
agrees with $|\cdot|_p$ on scalars, and is positive off zero.

In a fixed basis let $\|u\|$ be the maximum coordinate norm. The unit
sphere is sequentially compact. Indeed one can successively pass to
infinite subsequences with all coordinates fixed modulo $p^j$ for
$j=1,2,\ldots$, and take a diagonal subsequence. Completeness of
$\Q_p$ gives its limit. Continuity of the determinant and scaling by a
largest coordinate give $c\|u\|\le N(u)\le C_0\|u\|$ for some positive
$c,C_0$. Expanding $(u+v)^n$ and using the ultrametric inequality for
the coordinate norm gives
\[
 N(u+v)^n\le(C_0/c)\max_{0\le j\le n}
         N\left(\binom nj u^j v^{n-j}\right)
       \le(C_0/c)\max(N(u),N(v))^n .
\]
Taking $n$th roots and passing to the limit proves the ultrametric
inequality for $N$.

To obtain one choice on $\Omega$, enumerate its elements using integer
polynomials and their finite root sets. For each $n$ consider all lists
of absolute values realized on the first $n$ elements by nonarchimedean
extensions to the field they generate. Each level is nonempty by the
preceding construction. Each nonzero algebraic element has only finitely
many possible values, since at least two nonzero terms of a polynomial
annihilating it must tie for largest absolute value. The lists therefore
form a finitely branching tree with nodes at every level. Successively
choose a child with arbitrarily long extensions. Along the resulting
branch all absolute value axioms hold, since each instance involves just
finitely many field elements. The tree and the choices are coded by
finite lists of reals and sequences of such lists. Internal choice in the
function space $\R^\Omega$ gives the required family.

Finally, even for an extension given only as an ordinary absolute value,
the binomial expansion yields
$|u+v|_p^n\le(n+1)\max(|u|_p,|v|_p)^n$, which implies the ultrametric
inequality. In a monic integral equation a root of absolute value greater
than one would make the highest term strictly dominant.
\end{proof}

\begin{lemma}[A full step at an unramified prime]\label{lem:step}
Let $p\nmid\disc P$. If $Q$ has $p$-integral internal rational coefficients,
then for every extension as above
\[
                 |Q(\theta)|_p<1\quad\Longrightarrow\quad
                 |Q(\theta)|_p\le p^{-1}.
\]
\end{lemma}
\begin{proof}
Reduction of $P$ modulo $p$ is squarefree, since multiplication by $P'$
modulo $P$ has determinant $\pm\disc P$. Thus
$\mathbf F_p[T]/(\bar P)$ is a product of fields by the Chinese remainder
theorem. In this ring $\bar Q=\bar U\bar Q^2$ for some $\bar U$, obtained
by inverting the nonzero components and putting zero elsewhere. Lifting
the equality yields
\[
                   Q=UQ^2+VP+pR
\]
with $p$-integral coefficients. At $\theta$ the factor
$1-U(\theta)Q(\theta)$ is a unit if $|Q(\theta)|_p<1$, so the assertion
follows from $|R(\theta)|_p\le1$.
\end{proof}

\end{document}